\RequirePackage{fix-cm}
\documentclass[twocolumn,tighten]{aastex631}
\usepackage{amsmath}
\usepackage{booktabs}
\usepackage{etoolbox}
\makeatletter
\definecolor{orcidgreen}{HTML}{A6CE39}
\newcommand{\orcidbadge}{\hspace{2pt}\raisebox{-1pt}{
  \setlength{\unitlength}{1pt}\begin{picture}(9,9)
  \put(4.5,4.5){\color{orcidgreen}\circle*{9}}
  \put(4.5,4.5){\makebox(0,0){\color{white}\normalfont\fontsize{5}{5}\sffamily\bfseries\selectfont iD}}
  \end{picture}}}
\patchcmd{\new@author@def}{\ifeof1}{\ifeof1\orcidbadge}{}{
  \PackageError{orcidbadge}{AASTeX ORCID hook unavailable}{}}
\makeatother
\makeatletter
\renewenvironment{thebibliography}[1]{\global\bibtrue
\vspace{1.5pt}
\centerline{\normalsize REFERENCES}\nobreak\vspace{1pt}
\list{}{\parindent=0pt\parskip=0pt\parsep=0pt\itemsep=0pt\topsep=0pt
  \leftmargin=0.6em\itemindent=-0.6em\labelwidth=0pt\labelsep=0pt
  \fontsize{7.5pt}{8.0pt}\selectfont\frenchspacing\hyphenpenalty=5000
  \let\p@enumiv\@empty}
\raggedright\clubpenalty10000\widowpenalty10000\sfcode`\.\@m\relax
}{\endlist}
\def\subsection{\@startsection{subsection}{2}{\z@}{5.0pt plus 1pt minus 1pt}{2.0pt}
  {\normalsize\itshape\centering}}
\def\endacknowledgments{\egroup\par\unvbox\ackbox\vskip6pt}
\makeatother

\newcommand{\tgt}{GALEX~J052449.7$-$302020}
\newcommand{\Msun}{\,M_\odot}

\shorttitle{Testing the Limits of a Magnetic Dipole}
\shortauthors{Xiang \& Wei}

\pdftrailerid{}
\journalinfo{}
\hypersetup{pdfcreator={},pdfproducer={},pdfauthor={},pdftitle={}}
\newcommand{\RatioA}{1.8}
\newcommand{\AmpA}{1.98}
\newcommand{\RawA}{\(+445\)}
\newcommand{\ScaledA}{\(+112\)}
\newcommand{\ScaleA}{3.986}
\newcommand{\RatioB}{2.6}
\newcommand{\AmpB}{1.33}
\newcommand{\RawB}{\(-939\)}
\newcommand{\ScaledB}{\(-167\)}
\newcommand{\ScaleB}{5.614}
\newcommand{\RatioC}{4.7}
\newcommand{\AmpC}{9.28}
\newcommand{\RawC}{\(-4861\)}
\newcommand{\ScaledC}{\(-794\)}
\newcommand{\ScaleC}{6.123}
\newcommand{\MeanA}{2.86}
\newcommand{\ObsMeanA}{2.29}
\newcommand{\PredLagA}{\(+0.0037\)}
\newcommand{\ZeroScore}{\(+8.3\)}
\newcommand{\FdotValue}{(-2.31\pm7.71)\times10^{-9}}
\newcommand{\FCovValue}{3.67\times10^{-14}}

\begin{document}

\title{Testing the Limits of a Magnetic Dipole: Cross-Wavelength Predictions for a Rapidly Rotating Massive White Dwarf}

\correspondingauthor{Tao Xiang}
\author{Tao Xiang}
\affiliation{JouleBeat Research}
\email{tao@joulebeat.com}
\author[0000-0001-7488-5727]{Tianwen Wei}
\affiliation{JouleBeat Research}
\email{tianwen.wei@joulebeat.com}

\begin{abstract}
A physical model that fits one spectral region does not necessarily predict another. In $\sim10^2$\,MG white dwarfs, field strength, viewing geometry, and radiative transfer are tightly coupled, making cross-wavelength tests especially diagnostic. We identify such a testbed in \tgt, a rapidly rotating massive white dwarf with a 13.2-minute period recovered across twelve years of multi-survey photometry. Phase-resolved archival VLT/X-shooter spectroscopy confirms Zeeman-shifted hydrogen lines varying coherently on this period in both visible and ultraviolet--blue arms, supporting a single-star rotation interpretation. Fitting oblique dipoles solely to one visible feature and freezing all parameters, we evaluate exploratory predictions on three ultraviolet--blue lines excluded from fitting, although the blue spectra guided window and model selection. The preferred dipole partially reproduces the strongest blue line, yet fails on the other two amplitudes and on an observed single-night $+0.057\pm0.020$-cycle ($2.9\sigma$) inter-arm phase lag. Under explicit mirror-symmetry assumptions, this failure is physically informative---disfavoring symmetric field-and-atmosphere configurations and pointing toward missing physics such as non-axisymmetric fields, atmospheric inhomogeneity, or unmodeled radiative transfer. Conducted within the human-directed JouleBeat closed-loop workflow, this study extends automated discovery into formulating, freezing, and stress-testing physical models.

\end{abstract}


\section{Introduction}\label{sec:intro}

White dwarf mergers can leave massive, fast rotators with fields of $10^2$--$10^3$\,MG \citep{GarciaBerro2012,Ferrario2015,Schwab2021}. Several Zeeman components help distinguish field and viewing geometry \citep{Wickramasinghe2000}, as studied in RE~J0317$-$853 and ZTF~J1901+1458 \citep{Burleigh1999,Kulebi2010,Caiazzo2021}.

\tgt\ ($G_{\rm DR3}=17.27$, $d_{\rm DR4}=(90.6\pm0.4)$\,pc; Gaia DR3 2906123585718835328) has non-magnetic estimates of $T_{\rm eff}\approx22$--26\,kK and $M\approx1.19$--$1.27\Msun$ \citep{GentileFusillo2021,JimenezEsteban2023,Vincent2024}. Gaia XP favors DA, with strongly split lines blended at its resolution \citep{JimenezEsteban2023,Vincent2024,GarciaZamora2023}. Through 2026 December 13 we found no published period or phase-resolved spectra.

\begin{figure*}[t]
\centering
\vspace{-4pt}
\includegraphics[width=0.90\textwidth]{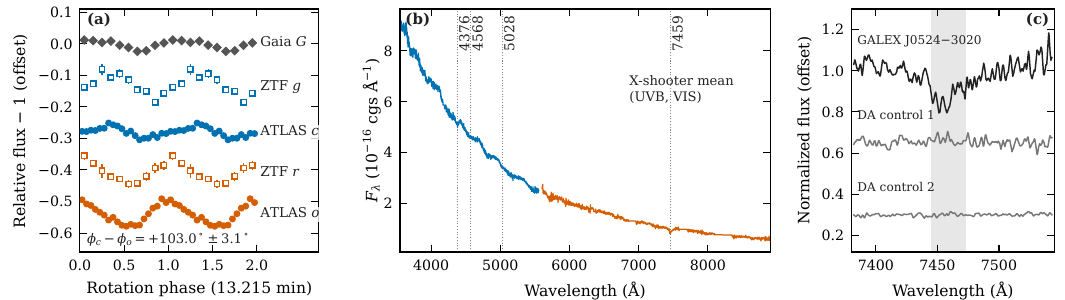}
\caption{(a) Gaia, ZTF and ATLAS photometry folded at the fixed frequency from the 12.2\,yr timing baseline, binned, offset and shown over two cycles; the ATLAS $c$ maximum follows $o$ by $103.0^\circ\pm3.1^\circ$. (b) Mean X-shooter UVB (blue) and VIS (orange) spectrum, smoothed, with the four analysed features marked. (c) The 7459\,\AA\ region (shaded: depth window) for \tgt\ and two DA white dwarfs observed with the same instrument.}
\vspace{-4pt}
\label{fig:discovery}
\end{figure*}

\section{Observations}\label{sec:obs}

\subsection{Photometric period and ephemeris}

The 97 clean Gaia DR4 $G$ measurements span 5.30\,yr \citep{Gaia2016,Gaia2026}; their highest periodogram peak has Baluev false-alarm probability $1.5\times10^{-14}$. The same signal leads the broadband search in 4930 ATLAS forced-photometry points spanning 11.15\,yr \citep{Tonry2018,Shingles2021,Heinze2018}. ZTF $g$ and $r$ (82 and 69 measurements) recover it at $A/\sigma_A=9.7$ and 8.1 \citep{Bellm2019,Masci2019}.

Over 12.2\,yr, a joint weighted fit to ATLAS $c,o$ and Gaia $G$ uses independent offsets and sine/cosine coefficients per band and phase $f\Delta t+\tfrac12\dot f\Delta t^2$, where $\Delta t=t_{\rm BJD_{TDB}}-2460000$. With independent residuals we obtain $P=792.92257\pm0.00006$\,s and $\dot P=(1.94\pm6.50)\times10^{-13}$\,s\,s$^{-1}$ ($|\dot P|<2.14\times10^{-12}$ at $3\sigma$). The fitted $\dot f=\FdotValue$\,d$^{-2}$, and $\mathrm{Cov}(f,\dot f)=\FCovValue$\,d$^{-3}$. Propagating the full covariance with gradient $(\Delta t,\Delta t^2/2)$ gives 0.011\,cycle (8.6\,s) at the spectroscopic epoch. For folding only we adopt the fixed frequency $108.9639813372$\,d$^{-1}$ and omit $\dot f$; a separate constant-frequency timing fit gives a phase uncertainty of 0.0062\,cycle. Relative spectroscopic phase errors are measured from the spectra.

The ATLAS $c$ maximum follows $o$ by $103.0^\circ\pm3.1^\circ$ in weighted ATLAS fits (Figure~\ref{fig:discovery}a), and Gaia BP follows RP by $100.77^\circ\pm33.07^\circ$ at the fixed folding frequency.

\begin{samepage}
\subsection{X-shooter spectroscopy}

ESO programme 116.294D.001 observed the star with X-shooter \citep{Vernet2011} on 2025 December 13 in three consecutive segments (about 2.2\,h, ten rotations; airmass 1.2--2.0); the data became public on 2026 December 13. We use the 83 UVB (65\,s) and 83 VIS (60\,s) exposures, reduced frame by frame with EsoRex \citep{Modigliani2010}. Each arm is phased on its own BJD$_{\rm TDB}$ mid-times; simultaneous UVB and VIS mid-times differ by 2.7--11.5\,s ($\le0.015$\,cycle), and the separate mid-times account for this offset.
\end{samepage}

In the VIS arm we measure the 7459\,\AA\ feature in the unmerged echelle order 22 (7218--7600\,\AA), which contains both the 7445--7473\,\AA\ core window and its continuum sidebands; all 83 frames pass quality cuts. In the pipeline-merged spectra a control window near the boundary between adjacent orders 21 and 22 shows a spurious $4.5\pm1.5$ percentage-point (pp) modulation, which falls to an insignificant $2.0\pm1.2$\,pp in the single order. Depth is defined as $1-F_{\rm core}/F_{\rm cont}$, with the continuum fitted linearly to the sidebands, and the same operator is applied to every frame and to the model spectra.

The human-directed JouleBeat workflow screened survey photometry and verified periods across archives. Frame-level checks confirmed VIS modulation and uncovered an order-boundary artifact, prompting single-order extraction before the cross-wavelength test.

\section{Two independent detectors}\label{sec:detect}

\begin{figure*}[t]
\centering
\vspace{-4pt}
\includegraphics[width=0.90\textwidth]{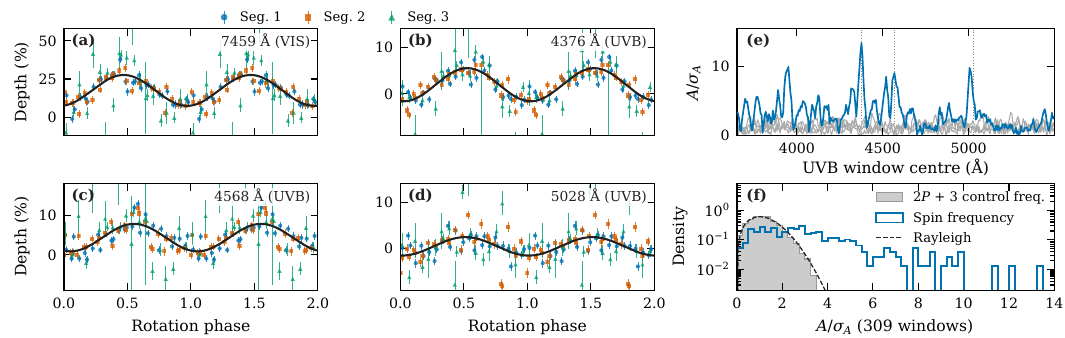}
\caption{(a)--(d) Feature depths in all 83 frames, folded on the photometric ephemeris and coloured by segment, with per-segment offsets removed and the best-fitting sinusoid (black); nine high-airmass segment-3 panel measurements fall off scale. (e) Modulation significance of 309 identical UVB windows at the spin frequency (blue) and at $2P$ and three control frequencies (grey); dotted lines mark the lines of Section~\ref{sec:predict}. (f) Distributions from (e); the controls follow the Rayleigh form expected for noise.}
\vspace{-4pt}
\label{fig:detect}
\end{figure*}

\subsection{Visible arm: the \texorpdfstring{7459\,\AA}{7459 angstrom} feature}

The 7459\,\AA\ depth swings between about 6\% and 26\% on the photometric period, with semi-amplitude $10.14\pm0.87$\,pp (Figure~\ref{fig:detect}a). Fundamental phases are consistent across segments (0.468, 0.483, 0.449). The two low-airmass segments give $5.9\sigma$; control windows show no signal.

\subsection{Ultraviolet--blue arm: a scan of 309 windows}

The 309-window UVB scan (24\,\AA\ cores, 6\,\AA\ steps) from 3650 to 5500\,\AA\ gives median $A/\sigma_A=2.69$, maximum 13.41 and 82 windows above 4 at $P$. At $2P$ and three control frequencies, medians are 1.04--1.28 and maxima 3.18--3.32 (Figure~\ref{fig:detect}e,f). For model comparison we used the 4376 and 4568\,\AA\ scan windows (ranks 1 and 10) and an additional off-grid window at 5028\,\AA. Their semi-amplitudes are $3.57\pm0.27$, $3.48\pm0.38$ and $1.99\pm0.39$\,pp. The evidence comes chiefly from modulation; static depths are only 1.8--2.6$\sigma$ relative to window-to-window scatter.

\subsection{Significance}

Within-segment time permutations gave exceedances of 0/10,000 at 7459\,\AA, 0/10,000 at 4376\,\AA, 0/10,000 at 4568\,\AA, and 1/10,000 at 5028\,\AA. A shared shuffle for 7459 plus 4376\,\AA\ also gave 0/10,000. For zero exceedances, the add-one estimate is $p_{\rm emp}=1/(N+1)=1.0\times10^{-4}$ and the one-sided 95\% Clopper--Pearson upper limit is $3.0\times10^{-4}$; the 5028\,\AA\ single-window estimate is $2.0\times10^{-4}$. A Bonferroni check over 310 windows (309 scan windows plus 5028\,\AA) gives $p=0.062$ for the off-grid line, short of our $4\sigma$ high-significance threshold.

Separately, the conservative Rayleigh-tail calibration gives $6.6\sigma$ at 7459\,\AA\ and $5.8\sigma$ and $4.5\sigma$ at 4376 and 4568\,\AA\ (Holm across the 309-window scan). Fisher's combination of the calibrated 7459 and 4376\,\AA\ probabilities gives $8.54\sigma$ (two-sided Gaussian equivalent) \emph{assuming statistical independence between arms}. No linear correlation was detected in the paired residuals ($r=0.043$, permutation $p=0.70$), consistent with that assumption. The joint tail is a parametric extrapolation beyond the permutation resolution.

\subsection{Companion limits}

The cross-correlation RV scatter is 36\,km\,s$^{-1}$ in UVB and 51\,km\,s$^{-1}$ in VIS. The 99.7\% semi-amplitude limits for circular motion are 24/39\,km\,s$^{-1}$ at $P$ and 26/38\,km\,s$^{-1}$ at $2P$, using injection amplitude recovery factors of 0.90/0.96. For a $0.2\Msun$ companion, the expected edge-on RV is 158 and 125\,km\,s$^{-1}$ at $P$ and $2P$, respectively; it would evade these limits only for near-face-on inclinations (thresholds $9^\circ$--$18^\circ$ across periods and arms). Edge-on companion mass limits are 0.03--0.06\,$M_\odot$. These tests and the timing limit favor a single rotating white dwarf.

\section{A cross-wavelength prediction test}\label{sec:predict}

\subsection{Design}

We fitted oblique-dipole models to the 83-frame 7459\,\AA\ depth series alone, using strong-field hydrogen Zeeman wavelengths and strengths \citep{Schimeczek2014}, angle-dependent weights for the $\pi$ and $\sigma$ components, limb darkening, a gravitational redshift of $+160$\,km\,s$^{-1}$, and the measurement operator of Section~\ref{sec:obs}. The primary model has Milne--Eddington line formation in local thermodynamic equilibrium. We then froze every parameter and computed, with no free UVB parameter, the mean depth, semi-amplitude and phase of 4376, 4568 and 5028\,\AA.

This exploratory cross-wavelength prediction test uses data excluded from fitting. The UVB data had been inspected during window and line-formation choices. We compare both dipole families under four approximate line-formation prescriptions, varying the source function, relative opacities or redshift.

\begin{table}[t]
\centering
\caption{Selected massive white dwarfs with signals below 20\,min.}
\label{tab:family}
\footnotesize
\setlength{\tabcolsep}{2.6pt}
\begin{tabular}{@{}lcccl@{}}
\toprule
Object & $M$ ($M_\odot$) & $P$ (min) & $B$ (MG) & Ref. \\
\midrule
SDSS J2211+1136 & 1.27 & 1.17 & 15 & 1 \\
WD J0426$-$5025 & 1.26--1.31 & 4.64$^{a}$ & 50--100 & 2, 3 \\
ZTF J2008+4449 & 1.12 & 6.56 & 400--600 & 4 \\
ZTF J1901+1458 & 1.33--1.37 & 6.94 & 600--900 & 5 \\
RE J0317$-$853 & 1.28--1.32$^{d}$ & 12.10 & 180--800 & 6--9 \\
\textbf{GALEX J0524$-$3020} & ${\approx}1.2$--$1.3^{b}$ & 13.22 & ${\sim}120^{c}$ & here \\
ZTF J2033+3229 & 1.21--1.27 & 14.97 & $\lesssim$few$^{e}$ & 10 \\
J0056$-$3347 & 1.245$^{f}$ & 17.12 & \nodata & 3, 11 \\
\bottomrule
\end{tabular}
\tablecomments{$P$ is photometric where the spin is ambiguous; $B$ is a surface range, model field or upper limit. $^a$9.28\,min for two poles; mass from Ref.~2. $^{b,c}$Non-magnetic mass and model-dependent field. $^d$ONe--CO at 30\,kK; hotter ONe model 1.38 at 50\,kK (Ref.~8); 725.7277\,s from Ref.~9. $^e$Janus, no detected splitting. $^f$ONe $1.245\pm0.011$, CO $1.291\pm0.008$; DAH?, field unmeasured. Refs.~(1) \citealt{Kilic2021b}; (2) \citealt{Kilic2023}; (3) \citealt{Xiang2026}; (4) \citealt{Cristea2026}; (5) \citealt{Caiazzo2021}; (6) \citealt{Barstow1995}; (7) \citealt{Burleigh1999}; (8) \citealt{Kulebi2010}; (9) \citealt{Vennes2003}; (10) \citealt{Caiazzo2023}; (11) \citealt{Jewett2026}.}

\end{table}

\subsection{Visible-arm fit}

A centred dipole fits 7459\,\AA\ with $B_p=128$\,MG, $i=46^\circ$, $\beta=48^\circ$ ($\chi^2=82.9$ for 78 degrees of freedom). Allowing an offset along the magnetic axis improves the fit to $\chi^2=72.6/77$ ($\chi^2_{\rm centered}-\chi^2_{\rm offset}=+10.31$, asymptotic $\chi^2_1$ $p=0.00132$), with $B_p=176$\,MG, $i=88^\circ$, $\beta=83^\circ$ and offset $a_z=+0.12\,R$. Its disk-averaged field spans 106--175\,MG over a rotation, so ``of order 120\,MG'' is model-dependent.

\begin{figure*}[t]
\centering
\vspace{-4pt}
\includegraphics[width=0.90\textwidth]{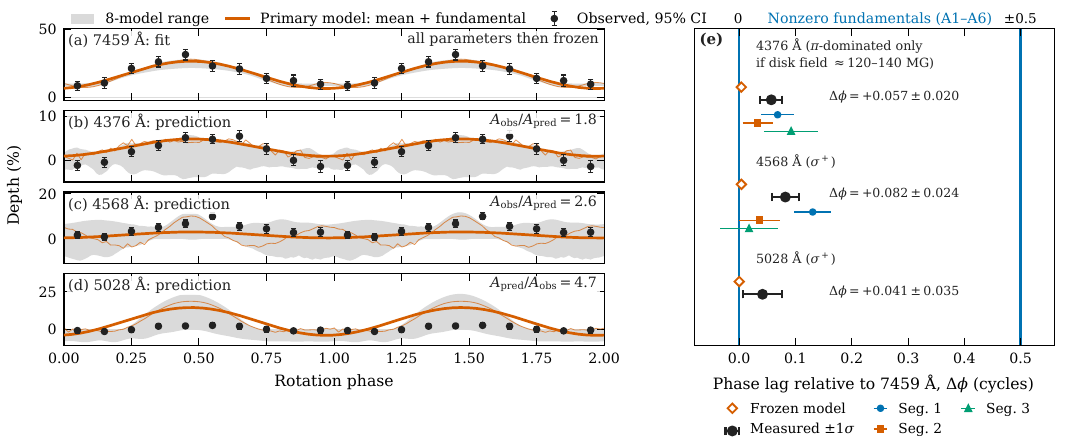}
\caption{(a)--(d) Ten observed phase-bin means with pointwise 95\% statistical intervals. Orange shows the model fitted at 7459\,\AA\ and frozen for the UVB test (thick: mean plus fundamental; thin: full waveform). Grey spans eight model variants, smoothed over 0.05\,cycle. Only 4376\,\AA\ is partly reproduced: its mean depth is close and the fundamental lies on the same half-cycle branch, with an amplitude deficit of $\RatioA$ and a residual lag. The amplitude ratios at 4568 and 5028\,\AA\ are $\RatioB$ and $\RatioC$. (e) Fundamental lags relative to 7459\,\AA, with per-segment estimates and frozen predictions; the 4376 and 4568\,\AA\ uncertainties include systematics. Blue lines mark the allowed relative phases of nonzero fundamentals under A1--A6.}

\vspace{-4pt}
\label{fig:predict}
\end{figure*}

\subsection{Predictions against data}

At 4376\,\AA\ the frozen offset dipole gives a mean depth of \MeanA\% (observed \ObsMeanA\%), fundamental lag \PredLagA\,cycle relative to its VIS prediction, and semi-amplitude \AmpA\,pp, a factor \RatioA\ below the data (Figure~\ref{fig:predict}b). At 4568 and 5028\,\AA, predicted semi-amplitudes of \AmpB\ and \AmpC\,pp undershoot and overshoot by \RatioB\ and \RatioC, respectively. On all frames we define $\Delta\chi^2=\chi^2_{\rm constant}-\chi^2_{\rm prediction}$, with the inverse-variance weighted mean as the constant and the full frozen waveform as the prediction. The raw scores are \RawA, \RawB\ and \RawC. Multiplying each frame's $\sigma$ by $\sqrt{\chi^2_\nu}$ from its window's segment-offset sinusoid ($\ScaleA$, $\ScaleB$, $\ScaleC$) gives \ScaledA, \ScaledB\ and \ScaledC.

Only the two offset Milne--Eddington variants recover the same fundamental branch at 4376\,\AA\ with appreciable amplitude (zero-redshift score \ZeroScore\ after rescaling). The pure-absorption offset variants give an opposite branch or a near-zero amplitude. All four centered models give negative mean depth there. Approximate opacity and source functions limit what Stokes $I$ alone can identify.

\subsection{What the failures constrain}

\emph{(A) Viewing angle and field strength.} If the relevant field is near 120--140\,MG and depth responds monotonically to opacity, the 4376\,\AA\ window traces H$\beta$ $\pi$ opacity (fraction 0.9894, versus mixed 0.2782 and 0.5211 in 100--120 and 140--160\,MG). Its fundamental lies in the same half-cycle as those of the $\sigma^+$ features at 4568 and 7459\,\AA, with finite lags. At fixed field strength the $\pi$ and $\sigma$ angular weights vary oppositely ($\sin^2\psi$ and $(1+\cos^2\psi)/2$ for viewing angle $\psi$), so this conditional comparison favors a changing visible field-strength distribution.

\emph{(B) Mirror symmetry.} Assume (A1) one axisymmetric field axis (including axial offsets and aligned multipoles), (A2) rigid rotation, (A3) atmospheric properties set by local field strength and viewing angles, (A4) a fixed, reflection-invariant depth operator on Stokes $I$, (A5) negligible velocity effects ($\lesssim26$\,km\,s$^{-1}$ corresponds to $\lesssim0.4$\,\AA\ at 4376\,\AA\ and $\lesssim0.65$\,\AA\ at 7459\,\AA), and (A6) stable rotation with each arm phased at its own BJD$_{\rm TDB}$ midpoint on the same ephemeris (2.7--11.5\,s accounted for). When the magnetic axis crosses the plane of the spin axis and sightline at $\phi_0$, reflection about that plane maps $\phi_0+\delta$ to $\phi_0-\delta$. The depth is even about $\phi_0$, so its fundamental sine coefficient vanishes in that reference frame. A nonzero fundamental has phase $\phi_0$ or $\phi_0+0.5$; higher harmonics can shift the waveform maxima. Reflection-paired disk grids recover the allowed branches as resolution increases. The small phase offsets of the frozen numerical waveforms reflect quadrature error. We omit phase comparisons for near-zero fundamentals.

The measured 4376\,\AA\ fundamental lags 7459\,\AA\ by $+0.057\pm0.020$\,cycle ($2.9\sigma$ including systematics; $3.1\sigma$ statistical). The shifts across three segments are $+0.068$, $+0.033$ and $+0.092$ ($\chi^2=1.49/2$). The window tests give 0.050--0.068 and nuisance regressions shift the lag by at most 0.003. The 4568\,\AA\ lag is $+0.082\pm0.024$ ($3.5\sigma$, including systematics). Its three-segment jackknife gives 0.046\,cycle, so we treat it as auxiliary. The 4376\,\AA\ result is single-night, post-selection tension conditional on A1--A6. Asymmetric fields or atmospheric structure, residual arm-dependent systematics and night-to-night fluctuations remain possible.

\emph{(C) Amplitudes.} The visible-arm fit misses the UVB amplitudes, which may reflect simplified line formation. The period is close to that of RE~J0317$-$853 (Table~\ref{tab:family}), with a cooler temperature, lower model field and no detected Balmer emission.

\section{Summary}\label{sec:summary}

GALEX J052449.7$-$302020 demonstrates that fitting a single spectral window does not guarantee predictive accuracy across wavelengths. While multi-survey timing and circular-orbit radial-velocity limits ($P$, $2P$) support a rapidly rotating single white dwarf, an oblique dipole constrained by the visible arm reproduces only one blue feature partially and shows single-night, post-selection tension with mirror symmetry under A1--A6. Rather than a mere fitting residual, these failures diagnose missing magnetic or atmospheric physics, which phase-resolved circular spectropolarimetry would help distinguish.

Within the human-directed JouleBeat-0 research system---which couples large language models with a scientific reasoning and verification harness---the workflow moved beyond automated cross-archive discovery and artifact diagnosis (identifying the spurious order-boundary modulation) to formulating, freezing, and testing a physical model against unfitted spectral data. The authors provided scientific direction and interpretation and assume full scientific responsibility.

\noindent\emph{Data availability.} Gaia DR4, ATLAS, IRSA and ESO archive the input observations. The companion package provides single-target photometry, reduced spectra and scripts for timing, depths, scans and waveform scores. ESO spectra support RV cross-correlation, injections, window shifts and paired resampling.

\let\internallinenumbers\relax
\begin{acknowledgments}
Based on observations made with ESO Telescopes at the La Silla Paranal Observatory under programme IDs 116.294D.001, 0104.C-0107(A) and 105.20ET.001.

This work has made use of data from the European Space Agency (ESA) mission {\it Gaia} (\url{https://www.cosmos.esa.int/gaia}), processed by the {\it Gaia} Data Processing and Analysis Consortium (DPAC, \url{https://www.cosmos.esa.int/web/gaia/dpac/consortium}). Funding for the DPAC has been provided by national institutions, in particular the institutions participating in the {\it Gaia} Multilateral Agreement.

The Asteroid Terrestrial-impact Last Alert System (ATLAS) project is primarily funded to search for Near-Earth asteroids through NASA grants NN12AR55G, 80NSSC18K0284, and 80NSSC18K1575; byproducts of the NEO search include images and catalogs from the survey area. The ATLAS science products have been made possible through the contributions of the University of Hawaii Institute for Astronomy, the Queen's University Belfast, the Space Telescope Science Institute, the South African Astronomical Observatory, and The Millennium Institute of Astrophysics (MAS), Chile.

Based on observations obtained with the Samuel Oschin Telescope 48-inch and the 60-inch Telescope at the Palomar Observatory as part of the Zwicky Transient Facility project. ZTF is supported by the National Science Foundation under Grants No.\ AST-1440341 and AST-2034437 and a collaboration including current partners Caltech, IPAC, the Oskar Klein Center at Stockholm University, the University of Maryland, University of California, Berkeley, the University of Wisconsin at Milwaukee, University of Warwick, Ruhr University, Cornell University, Northwestern University and Drexel University. Operations are conducted by COO, IPAC, and UW.

We thank the AWS Startup Team and Kery Peng for cloud computing infrastructure and support used in this work.

JouleBeat-0, including generative language-model components, assisted with literature review, analysis, code, data visualization, and manuscript drafting and editing. The authors are responsible for the interpretation and content.

\end{acknowledgments}

\facilities{VLT:Melipal (X-shooter), Gaia, ATLAS, PO:1.2m}

\software{EsoRex, Astropy \citep{Astropy2022}, SciPy \citep{Virtanen2020}, NumPy \citep{Harris2020}, JouleBeat-0}

\end{document}